\documentclass[11pt]{article}
\pdfoutput=1

\usepackage[a4paper,margin=2.3cm]{geometry}
\usepackage[T1]{fontenc}
\usepackage{lmodern}
\usepackage{amsmath}
\usepackage{graphicx}
\usepackage{xcolor}
\usepackage[numbers,square,comma,sort&compress]{natbib}
\usepackage[hidelinks]{hyperref}
\let\natcite\cite\renewcommand{\cite}[1]{\unskip~\natcite{#1}}

\newcommand{\Rs}{R_\odot}

\newcommand{\NDencFirst}{8}
\newcommand{\NDencLast}{27}
\newcommand{\NDdateFirst}{April 2021}
\newcommand{\NDdateLast}{March 2026}
\newcommand{\NDsnFirst}{25}
\newcommand{\NDsnLast}{94}
\newcommand{\NDsnMax}{161}
\newcommand{\NDsnMaxMonth}{October 2024}
\newcommand{\NDrFirst}{16.0}
\newcommand{\NDrLast}{9.9}
\newcommand{\NDhBelow}{811}
\newcommand{\NDhAll}{6{,}503}
\newcommand{\NDhAlf}{3{,}488}
\newcommand{\NDhSig}{6{,}144}
\newcommand{\NDpctAlfBelow}{89}
\newcommand{\NDpctAlfAbove}{52}
\newcommand{\NDhFill}{1{,}087}
\newcommand{\NDhFillAlf}{370}
\newcommand{\NDhSigAll}{6{,}144}

\newcommand{\NShAlfQ}{3{,}488}
\newcommand{\NSScMidLo}{0.88}
\newcommand{\NSScMidHi}{0.90}
\newcommand{\NSScThirty}{0.87}
\newcommand{\NSScTen}{0.71}
\newcommand{\NSShare}{7\%}
\newcommand{\NSVanH}{2{,}572}
\newcommand{\NSVanBoth}{2{,}449}
\newcommand{\NSVanMedDiff}{0.02}
\newcommand{\NSSpanUnscA}{66\%}
\newcommand{\NSSpanUnscB}{49\%}
\newcommand{\NSSpanUnscDropA}{\ensuremath{-}0.06}
\newcommand{\NSSpanUnscDropB}{\ensuremath{-}0.13}
\newcommand{\NSPerMin}{10.5}
\newcommand{\NSPerMax}{1901}
\newcommand{\NSfTop}{95}
\newcommand{\NSfBot}{0.53}

\newcommand{\NBenc}{24}
\newcommand{\NBperiR}{9.86}
\newcommand{\NBhalf}{5.5}
\newcommand{\NBnWin}{1{,}049}
\newcommand{\NBnAlf}{828}
\newcommand{\NBtIn}{0.94}
\newcommand{\NBtOut}{1.43}
\newcommand{\NBwIn}{6.0}
\newcommand{\NBwOut}{1.6}
\newcommand{\NBjumpIn}{2.0}
\newcommand{\NBjumpOut}{2.0}
\newcommand{\NBrIn}{17.4}
\newcommand{\NBrOut}{22.6}
\newcommand{\NBfBefore}{3.8}
\newcommand{\NBlowBefore}{25}
\newcommand{\NBslopeBefore}{\ensuremath{-}1.01}
\newcommand{\NBfInside}{9.1}
\newcommand{\NBlowInside}{9}
\newcommand{\NBslopeInside}{\ensuremath{-}0.54}
\newcommand{\NBfAfter}{4.1}
\newcommand{\NBlowAfter}{22}
\newcommand{\NBslopeAfter}{\ensuremath{-}0.90}
\newcommand{\NBfInsideLo}{7}
\newcommand{\NBfInsideHi}{12}
\newcommand{\NBvInsideLo}{200}
\newcommand{\NBvInsideHi}{540}
\newcommand{\NBvInBefore}{510}
\newcommand{\NBvInAfter}{310}
\newcommand{\NBmaIn}{0.7}
\newcommand{\NBvOutBefore}{510}
\newcommand{\NBvOutAfter}{390}
\newcommand{\NBmaOut}{1.4}
\newcommand{\NBrMaIn}{22.5}
\newcommand{\NBrMaOut}{17.9}
\newcommand{\NBdtIn}{0.5}
\newcommand{\NBdtOut}{0.4}
\newcommand{\NBfpLag}{7}
\newcommand{\NBrSame}{20}
\newcommand{\NBfSameIn}{3.9}
\newcommand{\NBfSameOut}{7.7}
\newcommand{\NMdt}{0.5}
\newcommand{\NMnWin}{28{,}800}
\newcommand{\NMcover}{95}
\newcommand{\NMmaxGap}{60}
\newcommand{\NMperMin}{1}
\newcommand{\NMperMax}{45}
\newcommand{\NMfMin}{0.37}
\newcommand{\NMfMax}{1}
\newcommand{\NMperOct}{36}
\newcommand{\NMshowTop}{0.32}
\newcommand{\NMhidden}{1.2}
\newcommand{\NMhiddenHi}{2.3}

\newcommand{\NFnMarked}{17}
\newcommand{\NFnEnc}{20}
\newcommand{\NFratio}{1.45}
\newcommand{\NFunmarked}{E9, E12, E21}
\newcommand{\NFfInMed}{6.5}
\newcommand{\NFfInLo}{4.9}
\newcommand{\NFfInHi}{9.1}
\newcommand{\NFfOutMed}{3.2}
\newcommand{\NFfOutLo}{2.5}
\newcommand{\NFfOutHi}{4.9}
\newcommand{\NFratMed}{1.9}
\newcommand{\NFratLo}{1.5}
\newcommand{\NFratHi}{2.8}
\newcommand{\NFdurMed}{2.2}
\newcommand{\NFdurLo}{0.6}
\newcommand{\NFdurHi}{3.6}
\newcommand{\NFnSteps}{34}
\newcommand{\NFmaMed}{1.2}
\newcommand{\NFmaLo}{0.33}
\newcommand{\NFmaHi}{3.0}
\newcommand{\NFnNear}{29}
\newcommand{\NFpctNearRef}{60}
\newcommand{\NFrStepLo}{9.9}
\newcommand{\NFrStepHi}{36.6}
\newcommand{\NFrStepMed}{18}
\newcommand{\NFrStepQLo}{14}
\newcommand{\NFrStepQHi}{23}
\newcommand{\NFfpHours}{6}
\newcommand{\NFsameDeg}{3}
\newcommand{\NFjumpDeg}{10}
\newcommand{\NFnSame}{21}
\newcommand{\NFnJump}{10}
\newcommand{\NFpctJumpRef}{17}
\newcommand{\NFnFlip}{4}
\newcommand{\NFnNoFlip}{30}
\newcommand{\NFpctFlipRef}{6}
\newcommand{\NFperiA}{16.0}
\newcommand{\NFperiNA}{2}
\newcommand{\NFperiMarkedA}{1}
\newcommand{\NFperiB}{13.3}
\newcommand{\NFperiNB}{7}
\newcommand{\NFperiMarkedB}{6}
\newcommand{\NFperiC}{11.4}
\newcommand{\NFperiNC}{5}
\newcommand{\NFperiMarkedC}{4}
\newcommand{\NFperiD}{9.9}
\newcommand{\NFperiND}{6}
\newcommand{\NFperiMarkedD}{6}
\newcommand{\NFnearMiss}{E9, E12 and E21}
\newcommand{\NFnearMissLo}{1.29}
\newcommand{\NFnearMissHi}{1.39}
\newcommand{\NFborder}{11, 14 and 27}
\newcommand{\NFborderLo}{1.48}
\newcommand{\NFborderHi}{1.49}
\newcommand{\NFratioStrict}{1.5}
\newcommand{\NFnMarkedStrict}{14}
\newcommand{\NFnStepsStrict}{28}
\newcommand{\NFratioClear}{1.6}
\newcommand{\NFnClear}{14}
\newcommand{\NFmarginal}{11, 14 and 27}
\newcommand{\NFgapLo}{1.49}
\newcommand{\NFgapHi}{1.62}
\newcommand{\NFgradual}{12}
\newcommand{\NFgradualIn}{1.39}
\newcommand{\NFgradualOut}{2.00}

\newcommand{\NSnRegions}{38}
\newcommand{\NSnMulti}{11}
\newcommand{\NSminH}{6}
\newcommand{\NSTenRIn}{27.4}
\newcommand{\NSTenUp}{1.8}

\newcommand{\NQcorMed}{0.45}
\newcommand{\NQwindMed}{0.57}
\newcommand{\NQwindNearMed}{0.48}
\newcommand{\NQwindFarMed}{0.63}
\newcommand{\NQpctBelowOne}{99}
\newcommand{\NQratio}{1.04}
\newcommand{\NQnCross}{34}
\newcommand{\NQcrossCorLo}{0.29}
\newcommand{\NQcrossCorHi}{0.70}

\newcommand{\NPTenLonIn}{337}
\newcommand{\NPTenLonOut}{50}

\newcommand{\NIvscMax}{89}
\newcommand{\NIuaMed}{570}
\newcommand{\NIuaLo}{360}
\newcommand{\NIuaHi}{900}
\newcommand{\NIdopLo}{0.82}
\newcommand{\NIdopHi}{1.18}
\newcommand{\NIdopPct}{18}
\newcommand{\NInDop}{7{,}494}
\newcommand{\NInEnc}{17}
\newcommand{\NIslopeCorona}{\ensuremath{-}0.69}
\newcommand{\NIslopeWind}{\ensuremath{-}1.14}
\newcommand{\NIlowCorona}{15}
\newcommand{\NIlowWind}{28}

\newcommand{\NVnCor}{2{,}887}
\newcommand{\NVvpMed}{105}
\newcommand{\NVvpLo}{17}
\newcommand{\NVvpHi}{166}
\newcommand{\NVvpMax}{171}
\newcommand{\NVvPeri}{191}
\newcommand{\NVvPeriLo}{148}
\newcommand{\NVxSpan}{29}
\newcommand{\NVfSpan}{2.6}
\newcommand{\NVslope}{0.05}
\newcommand{\NVslopeIn}{0.08}
\newcommand{\NVlamMed}{16}
\newcommand{\NVlamLo}{3}
\newcommand{\NVlamHi}{28}
\newcommand{\NVnSlowH}{43}
\newcommand{\NVfSlow}{6.2}

\newcommand{\NXslitH}{4}
\newcommand{\NXhCor}{6}
\newcommand{\NXrCor}{20}
\newcommand{\NXnCor}{32}
\newcommand{\NXfCor}{8.2}
\newcommand{\NXlowCor}{10}
\newcommand{\NXslopeCor}{\ensuremath{-}0.72}
\newcommand{\NXhNear}{6}
\newcommand{\NXrNear}{25}
\newcommand{\NXfNear}{4.2}
\newcommand{\NXlowNear}{21}
\newcommand{\NXslopeNear}{\ensuremath{-}0.52}
\newcommand{\NXdFar}{3}
\newcommand{\NXrFar}{50}
\newcommand{\NXfFar}{3.6}
\newcommand{\NXlowFar}{25}
\newcommand{\NXslopeFar}{\ensuremath{-}1.23}

\providecommand{\NFnMarked}{\textcolor{red}{?}}
\providecommand{\NFnEnc}{\textcolor{red}{?}}
\providecommand{\NFratio}{\textcolor{red}{?}}
\providecommand{\NFunmarked}{\textcolor{red}{?}}
\providecommand{\NFfInMed}{\textcolor{red}{?}}
\providecommand{\NFfInLo}{\textcolor{red}{?}}
\providecommand{\NFfInHi}{\textcolor{red}{?}}
\providecommand{\NFfOutMed}{\textcolor{red}{?}}
\providecommand{\NFfOutLo}{\textcolor{red}{?}}
\providecommand{\NFfOutHi}{\textcolor{red}{?}}
\providecommand{\NFratMed}{\textcolor{red}{?}}
\providecommand{\NFratLo}{\textcolor{red}{?}}
\providecommand{\NFratHi}{\textcolor{red}{?}}
\providecommand{\NFdurMed}{\textcolor{red}{?}}
\providecommand{\NFdurLo}{\textcolor{red}{?}}
\providecommand{\NFdurHi}{\textcolor{red}{?}}
\providecommand{\NFnSteps}{\textcolor{red}{?}}
\providecommand{\NFmaMed}{\textcolor{red}{?}}
\providecommand{\NFmaLo}{\textcolor{red}{?}}
\providecommand{\NFmaHi}{\textcolor{red}{?}}
\providecommand{\NFnNear}{\textcolor{red}{?}}
\providecommand{\NFpctNearRef}{\textcolor{red}{?}}
\providecommand{\NFrStepLo}{\textcolor{red}{?}}
\providecommand{\NFrStepHi}{\textcolor{red}{?}}
\providecommand{\NFfpHours}{\textcolor{red}{?}}
\providecommand{\NFsameDeg}{\textcolor{red}{?}}
\providecommand{\NFjumpDeg}{\textcolor{red}{?}}
\providecommand{\NFnSame}{\textcolor{red}{?}}
\providecommand{\NFnJump}{\textcolor{red}{?}}
\providecommand{\NFpctJumpRef}{\textcolor{red}{?}}
\providecommand{\NFnFlip}{\textcolor{red}{?}}
\providecommand{\NFnNoFlip}{\textcolor{red}{?}}
\providecommand{\NFpctFlipRef}{\textcolor{red}{?}}
\providecommand{\NFperiA}{\textcolor{red}{?}}
\providecommand{\NFperiNA}{\textcolor{red}{?}}
\providecommand{\NFperiMarkedA}{\textcolor{red}{?}}
\providecommand{\NFperiB}{\textcolor{red}{?}}
\providecommand{\NFperiNB}{\textcolor{red}{?}}
\providecommand{\NFperiMarkedB}{\textcolor{red}{?}}
\providecommand{\NFperiC}{\textcolor{red}{?}}
\providecommand{\NFperiNC}{\textcolor{red}{?}}
\providecommand{\NFperiMarkedC}{\textcolor{red}{?}}
\providecommand{\NFperiD}{\textcolor{red}{?}}
\providecommand{\NFperiND}{\textcolor{red}{?}}
\providecommand{\NFperiMarkedD}{\textcolor{red}{?}}
\providecommand{\NFnearMiss}{\textcolor{red}{?}}
\providecommand{\NFnearMissLo}{\textcolor{red}{?}}
\providecommand{\NFnearMissHi}{\textcolor{red}{?}}
\providecommand{\NFborder}{\textcolor{red}{?}}
\providecommand{\NFborderLo}{\textcolor{red}{?}}
\providecommand{\NFborderHi}{\textcolor{red}{?}}
\providecommand{\NFratioStrict}{\textcolor{red}{?}}
\providecommand{\NFnMarkedStrict}{\textcolor{red}{?}}
\providecommand{\NFnStepsStrict}{\textcolor{red}{?}}
\providecommand{\NIvscMax}{\textcolor{red}{?}}
\providecommand{\NIuaMed}{\textcolor{red}{?}}
\providecommand{\NIdopLo}{\textcolor{red}{?}}
\providecommand{\NIdopHi}{\textcolor{red}{?}}
\providecommand{\NIdopPct}{\textcolor{red}{?}}
\providecommand{\NInDop}{\textcolor{red}{?}}
\providecommand{\NInEnc}{\textcolor{red}{?}}
\providecommand{\NIslopeCorona}{\textcolor{red}{?}}
\providecommand{\NIslopeWind}{\textcolor{red}{?}}
\providecommand{\NIlowCorona}{\textcolor{red}{?}}
\providecommand{\NIlowWind}{\textcolor{red}{?}}
\providecommand{\NIuaLo}{\textcolor{red}{?}}
\providecommand{\NIuaHi}{\textcolor{red}{?}}
\providecommand{\NVnCor}{\textcolor{red}{?}}
\providecommand{\NVvpMed}{\textcolor{red}{?}}
\providecommand{\NVvpLo}{\textcolor{red}{?}}
\providecommand{\NVvpHi}{\textcolor{red}{?}}
\providecommand{\NVvpMax}{\textcolor{red}{?}}
\providecommand{\NVvPeri}{\textcolor{red}{?}}
\providecommand{\NVvPeriLo}{\textcolor{red}{?}}
\providecommand{\NVxSpan}{\textcolor{red}{?}}
\providecommand{\NVfSpan}{\textcolor{red}{?}}
\providecommand{\NVslope}{\textcolor{red}{?}}
\providecommand{\NVslopeIn}{\textcolor{red}{?}}
\providecommand{\NVlamMed}{\textcolor{red}{?}}
\providecommand{\NVlamLo}{\textcolor{red}{?}}
\providecommand{\NVlamHi}{\textcolor{red}{?}}
\providecommand{\NVnSlowH}{\textcolor{red}{?}}
\providecommand{\NVfSlow}{\textcolor{red}{?}}

\newcommand{\safefig}[2]{\includegraphics[width=#1]{#2}}

\title{\textbf{In situ evidence for the physical outer boundary of the solar corona from Parker Solar Probe}}

\author{\parbox{0.95\textwidth}{\centering
Zesen~Huang$^{1}$, Marco~Velli$^{1}$, Richard~J.~Morton$^{2}$, Lorenzo~Matteini$^{3}$, Jasmine~Wu$^{4}$, Yuliang~Ding$^{1}$, Kai~Jaffarove$^{1}$, Anna~Tenerani$^{5}$, Thomas~A.~Schad$^{6}$\\[4pt]
\small $^{1}$Department of Earth, Planetary, and Space Sciences, University of California, Los Angeles, CA 90095, USA\\
\small $^{2}$Department of Mathematics, Physics and Electrical Engineering, Northumbria University, Newcastle upon Tyne, NE1 8ST, UK\\
\small $^{3}$The Blackett Laboratory, Imperial College London, London, SW7 2AZ, UK\\
\small $^{4}$Marlborough School, Los Angeles, CA, USA\\
\small $^{5}$Department of Physics, The University of Texas at Austin, Austin, TX, USA\\
\small $^{6}$National Solar Observatory, 22 `\=Ohi`a K\=u Street, Pukalani, HI 96768, USA}}
\date{}

\begin{document}
\maketitle

\begin{abstract}
\noindent The outer boundary of the solar corona is conventionally defined by the Alfv\'en surface, the region (more complex than a simple surface) where the solar wind speed becomes greater than the Alfv\'en speed\cite{WeberDavis1967,Velli1993,Verdini09,DeForest2014,Cranmer2023}. This region, however, does not show fundamental changes in the characteristics of the solar wind or its embedded fluctuations. Here we show, using Parker Solar Probe data, that a region exists where the plasma and magnetic field fluctuation characteristics appear to change abruptly. Surveying Parker Solar Probe encounters \NDencFirst{} to \NDencLast, Alfv\'enic fluctuations are found to be in two distinct states. Close to the Sun, their energy is concentrated near \NFfInMed\,mHz ($\sim$2.5 minutes)\cite{Huang2024_2min}, consistent with remote sensing observations in the lower corona\cite{MortonSoler2025,Morton2026}, and the $1/f$ range is absent\cite{Huang2023_1f}. Farther out, the energy has spread into the $1/f$ range of solar-wind turbulence\cite{BrunoCarbone2013} and signatures of any characteristic launch frequency appear to be lost. In \NFnMarked{} of \NFnEnc{} encounters the probe passes between the two states abruptly, at a median of \NFrStepMed{} solar radii, close to but not at the Alfv\'en surface, even within a single coronal hole. We interpret this change as the crossing of a physical boundary, the coronal boundary, within which the plasma still carries the signal of its source.
\end{abstract}

The solar atmosphere consists of the photosphere, the chromosphere and the corona. The corona expands into the
solar wind, which fills the heliosphere. The outer boundary of the corona has historically been defined as the
Alfv\'en surface, where the speed of the solar wind $U$ overtakes the Alfv\'en speed $V_A$, that is, where the
Alfv\'en Mach number $M_A = U/V_A$ reaches one\cite{WeberDavis1967,DeForest2014,Cranmer2023}. The reason is that
Alfv\'en waves are the primary carriers of information in the solar-wind plasma: below the Alfv\'en surface,
information can propagate back towards the Sun, whereas beyond it, information can only propagate outwards, so the
surface defines a physical boundary. Parker Solar Probe (PSP), launched in 2018 to make the first measurements inside
the corona, now reaches 9.9\,$\Rs$ from the centre of the Sun\cite{Fox2016}. When it first crossed below the Alfv\'en
surface, on 28 April 2021, it was said to have entered the corona\cite{Kasper2021}, and it has since crossed the
surface many times\cite{Chhiber2024,Badman2025}. However, defining the boundary in this way is intrinsically
arbitrary\cite{Cranmer2023,Sioulas2026}, for two reasons. First, there is no drastic physical transition exactly at the
Alfv\'en surface\cite{Zank2022,Bandyopadhyay2022,Adhikari2026},
and low density alone often brings $M_A$ below one\cite{Liu2023,Jiao2024}. Second, the spherically polarized Alfv\'en
waves in the solar wind\cite{BarnesHollweg1974,Huang2026_solitary} carry radially outward ``jets'' in their velocity
perturbations, which by the Alfv\'en relation can be of the order of $V_A$ in switchbacks, where the radial magnetic
field reverses\cite{Gosling2009,Matteini2014,Bale2019,Huang2026_solitary,Ding2026}, so the measured $M_A$ depends on
the waves themselves. The outer boundary of the corona defined by the Alfv\'en surface is therefore arbitrary.

Yet the solar corona and the solar wind are two fundamentally different states of plasma. Eclipse images show the
corona organized into distinct structures: streamers, pseudostreamers and, in open-field regions, plumes. Its
fluctuations, and those of the layers below it, are dominated by a few characteristic frequencies: the five-minute
\emph{p}-modes in the photosphere\cite{Leighton1962,Ulrich1970}, the three-minute oscillations in the
chromosphere\cite{CarlssonStein1997}, and, in the corona, the Alfv\'enic waves observed with the Daniel K.\ Inouye
Solar Telescope (DKIST), whose power is enhanced near 4 to 5\,mHz, with narrow peaks near 3.5 and
6.4\,mHz\cite{Rimmele2020,MortonSoler2025,Morton2026}. The solar wind, on the other hand, is observed to be turbulent\cite{TuMarsch1995,BrunoCarbone2013}. Its turbulence has a distinctive spectrum: the trace power spectral
density (PSD) of the magnetic field, $P(f)$, has an inertial range close to the Kolmogorov scaling $f^{-5/3}$ and, at
lower frequencies, a range where it falls as $1/f$\cite{Bavassano1982,DenskatNeubauer1982,MatthaeusGoldstein1986,BrunoCarbone2013}.
Because $P(f)\,df = P(f)f\,d\ln f$, a $1/f$ spectrum spreads the fluctuation energy evenly over logarithmically spaced
frequencies, and this range has long been called the energy-containing range, the reservoir thought to power the
turbulent cascade\cite{TuMarsch1995,BrunoCarbone2013}. Measurements by PSP, however,
show a different picture. The $1/f$ range is
systematically missing in the solar-wind turbulence measured close to the Sun\cite{Huang2023_1f}, and a single coronal-hole outflow followed outward shows that it forms dynamically as the heliocentric distance increases\cite{Davis2023}. In the youngest solar wind, $P(f)f$ shows that the energy of the Alfv\'en
waves is concentrated near 8\,mHz ($\sim$2 minutes)\cite{Huang2024_2min}. Moreover, there are two distinct types of $1/f$ range\cite{Huang2025_1f}: one in compressible slow wind, which resembles classical flicker noise,
and one in incompressible Alfv\'enic wind, which behaves as an intrinsic feature of the turbulence and is absent closer
to the Sun.

Here we focus on the pristine Alfv\'enic solar wind measured by PSP. The Alfv\'en waves in such
wind pose an obvious paradox. Most of the time a spacecraft can be regarded as at rest in the solar absolute frame, so the
frequency it measures should equal the frequency in that frame. In a steady wind this frequency is conserved as the wave
travels outward\cite{Velli1993}, so it should keep the value set at its source, the coronal base. The $1/f$ energy-containing range of solar-wind turbulence, however, moves to lower and
lower frequencies as the heliocentric distance increases\cite{Huang2025_1f}. There are two possible origins for the
$1/f$ range: either it comes from the Sun\cite{MatthaeusGoldstein1986}, or it is created dynamically in the
wind\cite{Velli1989,Verdini2012,Chandran2018,Matteini2018}. In Alfv\'enic wind, previous observations have essentially
ruled out the first possibility\cite{Huang2023_1f,Davis2023,Huang2025_1f}, so the $1/f$ range must form somewhere between the Sun and the solar wind in which it is observed.
Where it forms, and whether the launch frequency is lost gradually or abruptly, has not been thoroughly investigated.

Here we systematically survey all PSP encounters from the rising to the declining phase of solar cycle 25, encounters 8 to 27 (E8--E27). We show that once PSP comes close enough to the Sun, the frequency that carries the fluctuation energy changes abruptly in coronal-hole outflows throughout the solar cycle, and that the change takes place in the vicinity of $M_A \sim 1$ rather than at $M_A = 1$ itself. We argue that this is not merely a change in the turbulence spectrum of the wind, but the crossing of a physical boundary into the solar corona, which we call the \textit{coronal boundary}. On its two sides the Alfv\'enic perturbations are in two distinct physical states.  In the corona, the perturbations are Alfv\'en waves that propagate on top of the otherwise
unperturbed coronal field and preserve the launch frequency in the solar absolute frame. In the solar wind, they become turbulent and form the $1/f$ range, losing their source information.
The boundary is thus defined by whether the plasma still carries the information of its source. 

\section*{Parker Solar Probe over solar cycle 25}

We use the public data from PSP encounters \NDencFirst{} to \NDencLast{}, from \NDdateFirst{} to \NDdateLast{}
(Fig.~\ref{fig:data}); encounter 28 (June 2026) is not yet public. Encounter \NDencFirst{} is the first in which PSP crossed below
the Alfv\'en surface\cite{Kasper2021}. Over this period the
13-month smoothed sunspot number, by which the minima and maxima of the solar cycle are dated\cite{SILSO}, rose from \NDsnFirst{} to its maximum of
\NDsnMax{} in \NDsnMaxMonth{} and fell back to \NDsnLast{}, while the perihelion of PSP moved inward from \NDrFirst\,$\Rs$ to
\NDrLast\,$\Rs$. For each encounter we take the 7 days before and after perihelion and divide them into four-hour windows
stepped by 15 minutes, using the magnetic field from FIELDS\cite{Bale2016}, the proton velocity from SPAN-i\cite{Kasper2016,Livi2022}
and the electron density from quasi-thermal noise (QTN) spectroscopy\cite{Moncuquet2020} (Methods).

The Alfv\'en Mach number of a window, $M_A = \langle V_r\rangle/\langle V_A\rangle$, places it below ($M_A < 1$) or
above the Alfv\'en surface.  PSP spent no time below the Alfv\'en surface before encounter \NDencFirst{}
(Fig.~\ref{fig:data}c); from encounter \NDencFirst{} on, every encounter reached below it, for a total of \NDhBelow\,h out of
\NDhAll\,h with a measured $M_A$.  Of the \NDhSig\,h in which both $M_A$ and the normalized cross helicity $\sigma_c$ of the fluctuations are measured, \NDhAlf\,h are highly Alfv\'enic, $|\sigma_c| > 0.75$ (Methods; Fig.~\ref{fig:data}b): \NDpctAlfBelow\% of the time below the Alfv\'en surface and \NDpctAlfAbove\% above it.

\section*{Crossings of the coronal boundary}

Figure~\ref{fig:boundary} shows encounter \NBenc{} (June 2025), with perihelion at \NBperiR\,$\Rs$, over the \NBhalf{}
days on either side of perihelion in which $\sigma_c$ is measured without a break; \NBnAlf{} of these \NBnWin{}
windows are highly Alfv\'enic. In each window we compute the wavelet power spectrum $P(f)$ of the magnetic field and the
frequency that carries its energy, $f_E$, whose logarithm is the mean of $\ln f$ weighted by the energy per logarithmic
frequency, $P(f)f$ (Methods). The spectrogram shows two distinct states (Fig.~\ref{fig:boundary}g). Around
perihelion the energy is concentrated near a median $f_E$ of \NBfInside\,mHz ($\sim$2 minutes), the waves of Huang et
al.\cite{Huang2024_2min}, and $f_E$ stays between \NBfInsideLo{} and \NBfInsideHi\,mHz in 90\% of the windows. Only
\NBlowInside\% of the energy lies below 1\,mHz and the spectrum between 0.5 and 2\,mHz is $P\propto f^{\NBslopeInside}$: the $1/f$ range
is absent. Away from perihelion the energy reaches down to the lowest frequencies the windows resolve: \NBlowBefore\% of
it on the way in and \NBlowAfter\% on the way out lies below 1\,mHz, and the spectrum in the same band falls as
$P \propto f^{\NBslopeBefore}$ and $f^{\NBslopeAfter}$, close to $1/f$, and $f_E$ is \NBfBefore{} and \NBfAfter\,mHz.

The change between the two states is abrupt. On the way in, \NBtIn{} days before perihelion and at \NBrIn\,$\Rs$, $f_E$
rises by a factor of \NBjumpIn; \NBtOut{} days after perihelion, at \NBrOut\,$\Rs$ on the way out, it falls back by a
factor of \NBjumpOut.  The two changes take \NBwIn\,h and \NBwOut\,h (10\% to 90\% of the change; Methods),
about as sharp as four-hour windows can resolve, and the wind on both sides of both changes is highly Alfv\'enic. We take
the two changes to be crossings of the coronal boundary, where PSP enters and leaves the corona. We call the time
between them the corona and the time outside them the solar wind.

\begin{figure}[p]
\centering
\safefig{\textwidth}{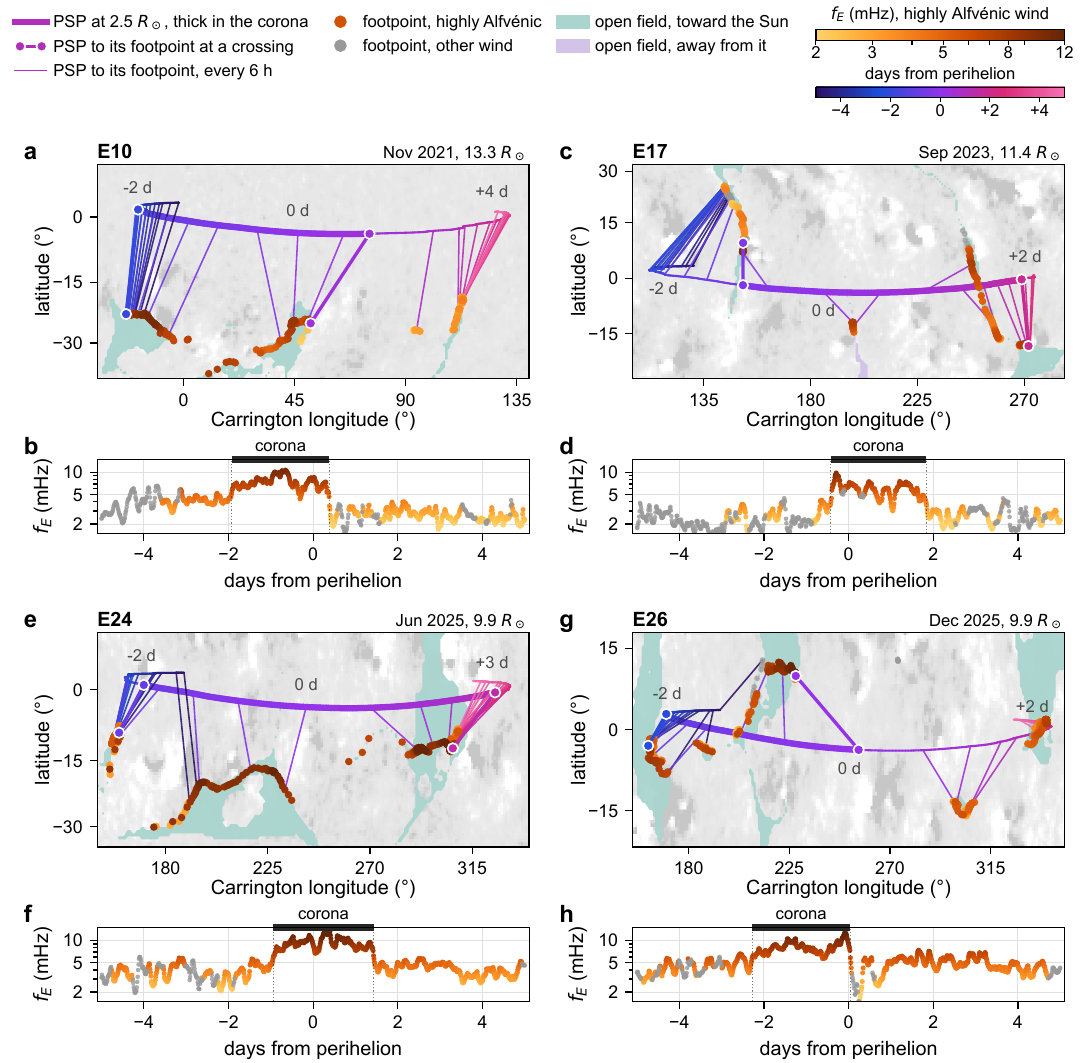}
\caption[Where the wind comes from in four encounters]{\textbf{Where the wind comes from in four encounters.} \textbf{a}, \textbf{c}, \textbf{e}, \textbf{g}, Footpoints on the photosphere of the four-hour windows of Fig.~\ref{fig:spectrograms}, from ballistic mapping to a source surface at 2.5\,$\Rs$ and a potential-field model (Methods), coloured by $f_E$ in highly Alfv\'enic wind and grey in other wind. Lines every 6\,h join PSP's point on the source surface to its footpoint; they and PSP's track are coloured by date (days marked on the track). On the track, the time between the two crossings, which we take to be inside the corona, is drawn thicker; at each crossing, a heavier line with a small dot at each end joins PSP to its footpoint. Shading, open field pointing towards the Sun (teal) or away from it (purple), over the photospheric field (grey). \textbf{b}, \textbf{d}, \textbf{f}, \textbf{h}, $f_E$ against time in the same colours, with the crossings (dotted lines) and the time between them (bar). \textbf{a}, \textbf{b}, Encounter 10 (November 2021); \textbf{c}, \textbf{d}, 17 (September 2023); \textbf{e}, \textbf{f}, 24 (June 2025); \textbf{g}, \textbf{h}, 26 (December 2025).}
\label{fig:pfss}
\end{figure}

The coronal boundary is not set by the distance from the Sun. The orbit is symmetric about perihelion, but the interval of
high $f_E$ is not: at \NBrSame\,$\Rs$, $f_E$ is \NBfSameIn\,mHz on the way in and \NBfSameOut\,mHz on the way out. It is not
the Alfv\'en surface either (Fig.~\ref{fig:boundary}b). PSP went below the Alfv\'en
surface at \NBrMaIn\,$\Rs$, \NBdtIn{} days before the first crossing, and came back above it at \NBrMaOut\,$\Rs$, \NBdtOut{} days
before the second. The first crossing is therefore inside the Alfv\'en surface, at $M_A \approx \NBmaIn$, and the second
outside it, at $M_A \approx \NBmaOut$: both are near $M_A = 1$, but neither is at it. Finally, the crossings are not changes of
stream. Between the crossings the radial speed of the wind ranges from \NBvInsideLo{} to
\NBvInsideHi\,km\,s$^{-1}$ and its footpoint, traced back to the photosphere with a potential-field model
(Methods), jumps to another coronal hole, while $f_E$ stays high (Fig.~\ref{fig:boundary}d,g; Fig.~\ref{fig:pfss}e,f). At
the crossings themselves the wind slows both times, from \NBvInBefore{} to \NBvInAfter\,km\,s$^{-1}$ on the way in and from \NBvOutBefore{} to
\NBvOutAfter\,km\,s$^{-1}$ on the way out: the speed changes in the same direction at the two crossings, whereas $f_E$ changes in
opposite directions.

Figure~\ref{fig:cuts} shows the spectra behind the two states at three times around the second crossing, during which the footpoint stays in one coronal hole. At \NXrCor\,$\Rs$, \NXhCor\,h before the crossing, the energy is concentrated near $f_E = \NXfCor$\,mHz, \NXlowCor\% of it lies below 1\,mHz and the spectrum between 0.5 and 2\,mHz is $f^{\NXslopeCor}$. At \NXrNear{} and \NXrFar\,$\Rs$, \NXhNear\,h and \NXdFar{} days after it, $f_E$ is \NXfNear{} and \NXfFar\,mHz, \NXlowNear\% and \NXlowFar\% of the energy lie below 1\,mHz, and the spectrum is $f^{\NXslopeNear}$ and $f^{\NXslopeFar}$.

Encounter \NBenc{} is not a special case. Figure~\ref{fig:spectrograms} shows the same spectrogram for every encounter from \NDencFirst{} to \NDencLast. In each we
find the two times that best split $f_E$ into three levels (Methods). In \NFnMarked{} of the \NFnEnc{}
encounters, $f_E$ between these times is at least \NFratio{} times higher than on either side, and we take them to be crossings
of the coronal boundary, as in encounter \NBenc. In these encounters $f_E$ has a median of \NFfInMed\,mHz (\NFfInLo{} to \NFfInHi\,mHz) in the corona against
\NFfOutMed\,mHz (\NFfOutLo{} to \NFfOutHi\,mHz) in the solar wind, a factor of \NFratMed{} (\NFratLo{} to \NFratHi), and PSP spends \NFdurLo{} to \NFdurHi{} days in the corona, with a median of \NFdurMed{} days. 

Counted by perihelion distance, PSP crosses the coronal boundary in \NFperiMarkedA{} of the \NFperiNA{} encounters with perihelion at
\NFperiA\,$\Rs$, \NFperiMarkedB{} of \NFperiNB{} at \NFperiB\,$\Rs$, \NFperiMarkedC{} of \NFperiNC{} at \NFperiC\,$\Rs$
and \NFperiMarkedD{} of \NFperiND{} at \NFperiD\,$\Rs$. The other encounters, \NFnearMiss, fall short of this factor on one side, where it is \NFnearMissLo{} to \NFnearMissHi. 

In these encounters too, the coronal boundary is neither at a fixed distance from the Sun nor at the Alfv\'en surface. The \NFnSteps{} crossings
lie between \NFrStepLo{} and \NFrStepHi\,$\Rs$ from the Sun, at a median of \NFrStepMed\,$\Rs$, with half of them between \NFrStepQLo{} and \NFrStepQHi\,$\Rs$. At the crossings, $M_A$
ranges from \NFmaLo{} to \NFmaHi, with a median of \NFmaMed; \NFnNear{} of the \NFnSteps{} lie within a factor of two of
$M_A = 1$, against \NFpctNearRef\% of the highly Alfv\'enic windows shown in Fig.~\ref{fig:spectrograms}, so the coronal boundary
lies near the Alfv\'en surface but not on it. A crossing is not a change of magnetic sector either: the polarity of the field, indicated by the sign of $\sigma_c$ in Fig.~\ref{fig:spectrograms}, is the same in the \NFfpHours\,h before and after \NFnNoFlip{} of the
\NFnSteps{} crossings; it reverses at \NFnFlip, against \NFpctFlipRef\% of times sampled every \NFfpHours\,h through the
same encounters.

The wind between the crossings is coronal-hole outflow, and it comes from many different coronal holes. Traced back to the photosphere, the highly Alfv\'enic windows between the crossings of the \NFnMarked{} encounters
land in \NSnRegions{} separate open regions of the potential-field model, counting the regions that hold at least \NSminH\,h of them, and in \NSnMulti{} encounters in more than one (Methods).  $f_E$ stays high when the footpoint moves from one region to another between the crossings, as in two of the four encounters of Fig.~\ref{fig:pfss}: in encounter 10 east from \NPTenLonIn$^\circ$ to \NPTenLonOut$^\circ$ longitude (Fig.~\ref{fig:pfss}a,b), and in encounter 24 out of its
small open region into the large southern coronal hole, \NBfpLag\,h after the first crossing (Fig.~\ref{fig:pfss}e,f).

A crossing does not require a change of source either. At \NFnSame{} of the \NFnSteps{} crossings, the footpoint of the wind moves by less
than \NFsameDeg$^\circ$ between the \NFfpHours\,h before and the \NFfpHours\,h after the crossing (Methods). At \NFnJump{} it moves by more than \NFjumpDeg$^\circ$, which happens at only \NFpctJumpRef\% of times sampled
the same way, so a crossing and a change of source sometimes coincide. In all
four encounters of Fig.~\ref{fig:pfss}, the first crossing happens within a single source. The second crossing happens on a
fixed footpoint in encounters 17 and 24 (Fig.~\ref{fig:cuts}b for encounter 24) and
coincides with a footpoint jump in encounters 10 and 26.

The first crossing of encounter 10 is the clearest case of a crossing within a single coronal hole. On the way in, PSP sampled a single fast stream from one coronal hole between 45.7 and 17.4\,$\Rs$\cite{Badman2023,Davis2023}, in which the spectrum at low frequencies steepens with distance from $f^{-0.61}$ to $f^{-0.94}$, so that the $1/f$ range forms as the wind expands\cite{Davis2023}. The crossing lies inside this stream, at \NSTenRIn\,$\Rs$, where $f_E$ rises by a factor of \NSTenUp{} while the footpoint stays near \NPTenLonIn$^\circ$. Within a single coronal hole, the change is still abrupt.

\section*{Interpreting the measured frequencies}

Calling the two states the corona and the solar wind rests on reading $f_E$ as the frequency of the waves in the frame of the Sun. PSP measures the waves in its own frame, while the corona and the wind are nearly steady in the frame of the Sun, in
which an outward Alfv\'en wave keeps the frequency $f_0$ at which it was launched. Moving radially at $V_{r,\rm PSP}$,
PSP measures $f_{\rm PSP} = f_0\,(U + V_A - V_{r,\rm PSP})/(U + V_A)$\cite{Huang2024_2min} (Methods).
Near the Alfv\'en surface, within a factor of two of $M_A = 1$, $U + V_A$ is typically \NIuaMed\,km\,s$^{-1}$
(\NIuaLo{} to \NIuaHi\,km\,s$^{-1}$ in 90\% of the windows), while $|V_{r,\rm PSP}|$ is at most
\NIvscMax\,km\,s$^{-1}$. The radial motion therefore changes the frequency by a factor of \NIdopLo{} to \NIdopHi{} in
90\% of the windows, far less than the factor of two at the crossings, and smoothly rather than abruptly.

PSP moves faster across the nearly radial field than along it, which raises a second possibility: in the frame of the Sun, at a median of
\NVvpMed\,km\,s$^{-1}$ in the corona (\NVvpLo{} to \NVvpHi\,km\,s$^{-1}$ in 90\% of the windows) and up to
\NVvpMax\,km\,s$^{-1}$ at perihelion. This motion does not shift waves that travel along the field, but it can sweep
structures fixed in the frame of the Sun past PSP. To
produce the high $f_E$ of the corona in this way, the open field of the corona would have to be filled with periodic magnetic structures of
large amplitude, about \NVlamMed\,Mm apart across the field (\NVlamLo{} to \NVlamHi\,Mm), in every encounter.
Structures carried by the expanding open field are swept past PSP at a frequency proportional to $V_\perp/R$, which
varies by a factor of \NVxSpan{} across the corona; $f_E$ varies by a factor of \NVfSpan{} and does not follow it, so their spacing would also have to
change in step with PSP's speed. We consider this implausible. Moreover, where PSP nearly corotates with the Sun, with $V_\perp$ below
20\,km\,s$^{-1}$ for \NVnSlowH\,h, $f_E$ is still \NVfSlow\,mHz, and $f_E$ changes abruptly at the crossings, where
$V_\perp$ changes smoothly. To within about \NIdopPct\%, PSP therefore measures the frequencies that the waves have in
the frame of the Sun, provided that the waves themselves evolve little through nonlinear processes. On this reading, $f_E$ in the corona is the frequency at which the waves were launched.

Remote sensing of the low corona supports this reading. Morton et al.\cite{Morton2026} measured Alfv\'enic waves on open field low in the corona: in polar coronal holes throughout the solar cycle with the Solar Dynamics Observatory, and in a polar and an equatorial coronal hole with the Upgraded Coronal Multi-channel Polarimeter. In each case the energy per logarithmic frequency peaks between 4 and 8\,mHz, with the shape predicted for waves driven by convection at the solar surface. The average of 270 highly Alfv\'enic PSP intervals inside 15\,$\Rs$ and below the Alfv\'en surface has a similar distribution, peaking at 5.6\,mHz, from which they conclude that the spectrum set below the corona survives at least to the Alfv\'en surface. The coronal $f_E$ of \NFfInMed\,mHz found here falls in the same band, although $f_E$ is the centre of the energy over a wider band and not a peak frequency. Our survey adds how far out this holds: up to the coronal boundary, which PSP crosses between \NFrStepLo{} and \NFrStepHi\,$\Rs$ and at no fixed $M_A$, and beyond which the energy sits at lower frequencies.

The solar-wind side of the boundary raises a different question: whether its $1/f$ range is a spectrum in frequency at all. If the fluctuations there vary mostly across the field, a spacecraft measures them as a frequency only when the plasma is swept past it (Taylor's hypothesis\cite{Taylor1938}). The $1/f$ range could then be present on both sides of the boundary as spatial structure, hidden in the corona, where the waves at the launch frequency dominate what PSP measures, and revealed once the wind outruns the Alfv\'en speed. The boundary would then be a threshold of the observation near $M_A = 1$ and not a change of the plasma. Three properties of the crossings argue against this reading, although they do not exclude it. The crossings are abrupt, whereas a threshold of this kind should act gradually as the wind speed overtakes the Alfv\'en speed. They are not tied to $M_A = 1$: at the crossings $M_A$ ranges from \NFmaLo{} to \NFmaHi. And the fluctuations of the $1/f$ range are not small structures superposed on the field. They are the large rotations of the field itself at nearly constant $|B|$ (Fig.~\ref{fig:boundary}c,f), with $|\sigma_c| > 0.75$ in every window used here: outward Alfv\'en waves, whose frequency in the frame of the Sun does not depend on how fast the wind carries them. A direct test would be to sample a model field that is broad in wavenumber and peaked in frequency as PSP would on either side of $M_A = 1$; we have not made it.

\section*{Formation of the $1/f$ range}

\begin{figure}[t]
\centering
\safefig{\textwidth}{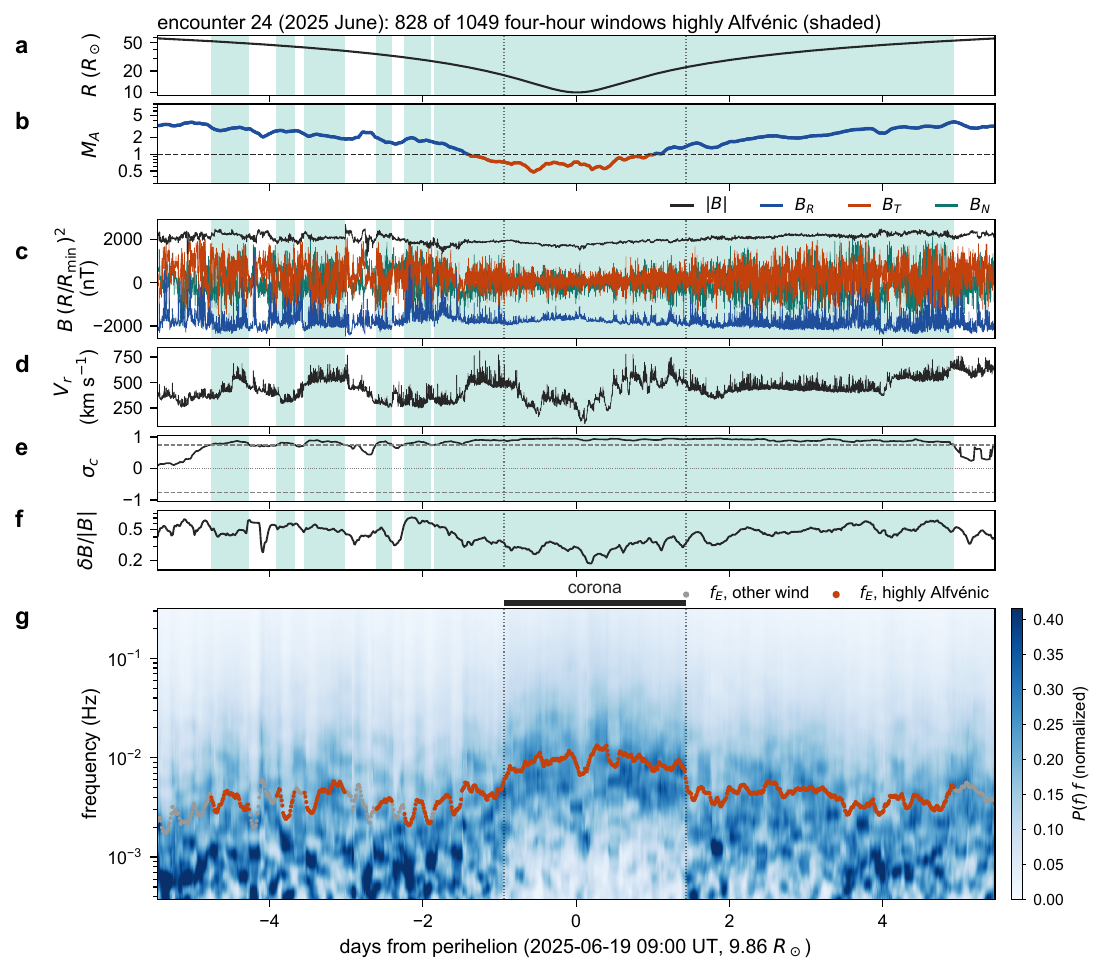}
\caption[An abrupt change in the energy-carrying frequency]{\textbf{An abrupt change in the energy-carrying frequency in encounter \NBenc.} Four-hour windows within
\NBhalf{} days of perihelion (2025 June 19, 09:00 UT, \NBperiR\,$\Rs$), at their centres, the
longest time on both sides of perihelion over which $\sigma_c$ is measured without a break (farther out, SPAN-i
samples only once every 224\,s); shading marks the highly Alfv\'enic
windows (Methods). \textbf{a}, Heliocentric distance $R$. \textbf{b}, Alfv\'en Mach number, below
(vermilion) and above (blue) the Alfv\'en surface $M_A = 1$ (dashed line). \textbf{c}, Magnetic field components and magnitude, 1-min averages, each multiplied by $(R/R_{\min})^2$ to
take out the $R^{-2}$ fall-off. \textbf{d}, Radial proton velocity,
1-min averages. \textbf{e}, Normalized cross helicity $\sigma_c$ of the fluctuations, positive throughout because the field points towards the Sun and the waves propagate away from it (Methods); dashed lines mark the threshold of highly Alfv\'enic
wind. 
\textbf{f}, Relative amplitude of the fluctuations, $\delta B/|B|$, on a logarithmic scale, where $\delta B^2$ is
the trace power integrated over all frequencies, the variance of the field over the window, and $|B|$ the mean field
strength of the window. \textbf{g}, $P(f)f$ of each window up to \NMshowTop\,Hz, normalized to unit area over $\ln f$ on the band from which $f_E$ is
computed, \NMfMin\,mHz to \NMfMax\,Hz (Methods), and $f_E$ (dots: orange,
highly Alfv\'enic; grey, other wind). The bar
above panel g spans the time between the two crossings, the abrupt changes of $f_E$ (Methods), which we take to be inside the
corona. Faint dotted lines in every panel mark the two crossings.}
\label{fig:boundary}
\end{figure}

\begin{figure}[p]
\centering
\safefig{\textwidth}{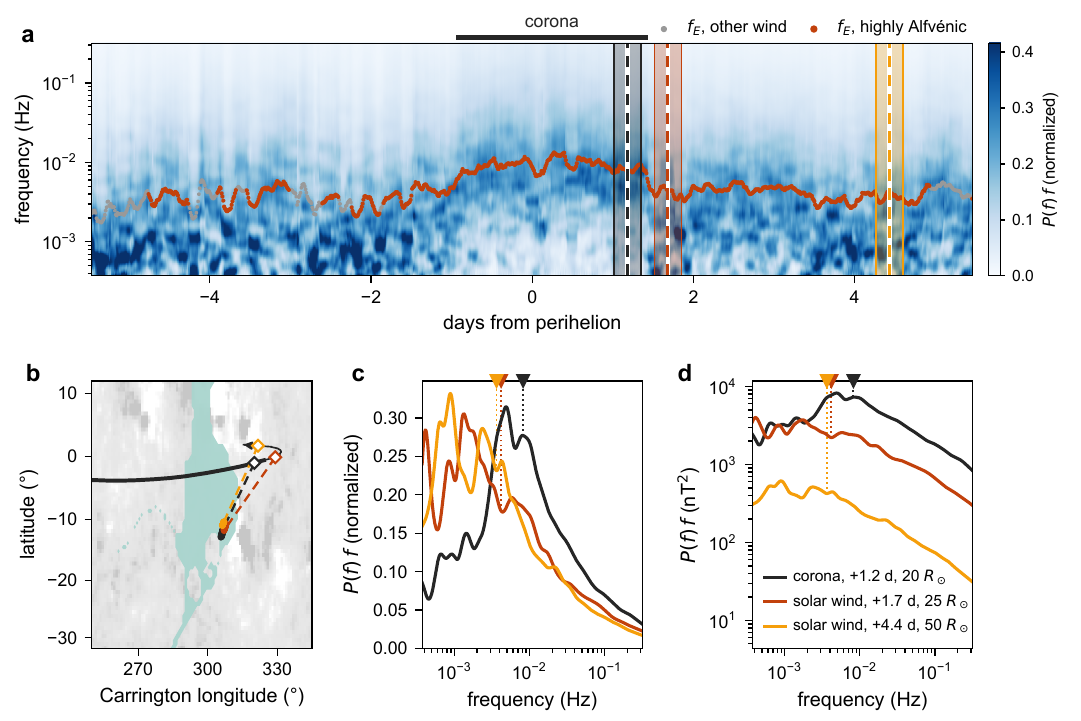}
\caption[Spectra in the corona and in the solar wind from one coronal hole]{\textbf{Spectra in the corona and in the solar wind from one coronal hole.} \textbf{a}, Normalized $P(f)f$ of the four-hour windows of encounter \NBenc{} with $f_E$ of each window, as in Fig.~\ref{fig:boundary}g; the bar marks the time between the two crossings. Dashed lines mark three cuts: \NXhCor\,h before the second crossing (black), and \NXhNear\,h (orange) and \NXdFar{} days (light orange) after it; shading marks the windows averaged at each cut (\textbf{c}, \textbf{d}). \textbf{b}, Footpoints of the windows of the three cuts (dots) on the open field of the potential-field model, drawn as in Fig.~\ref{fig:pfss}e; a dashed line joins PSP's point on the source surface at each cut (diamond) to its footpoint. The black line is PSP's track on the source surface, thicker between the two crossings; PSP moves towards larger longitudes through perihelion and turns back after the second crossing (arrowhead). All three cuts map to the same open region. \textbf{c}, Normalized $P(f)f$ at the three cuts, each the mean over the highly Alfv\'enic windows centred within \NXslitH\,h of the cut (\NXnCor{} windows each). \textbf{d}, The same three spectra without normalization, on a logarithmic scale, where a $1/f$ range is flat. In \textbf{c} and \textbf{d}, a triangle and a dotted line mark $f_E$ of each spectrum.}
\label{fig:cuts}
\end{figure}

Read in this way, the crossings show where the launch frequency is lost and the $1/f$ range begins to form. In the corona the energy sits at the launch frequency and the $1/f$ range is absent; in the solar wind the spectrum is close to $1/f$ (Fig.~\ref{fig:boundary}g; Fig.~\ref{fig:cuts}). This holds in every encounter with crossings: between 0.5 and 2\,mHz the spectrum is steeper in the solar wind than in the corona in all \NInEnc, with median slopes of $\NIslopeWind$ against $\NIslopeCorona$, and the share of the energy below 1\,mHz is \NIlowWind\% against \NIlowCorona\%. In Alfv\'enic wind the $1/f$ range is therefore not inherited from the Sun\cite{MatthaeusGoldstein1986} but created in the wind\cite{Velli1989,Verdini2012,Chandran2018,Matteini2018}, as earlier observations indicated\cite{Huang2023_1f,Davis2023,Huang2025_1f}. What the crossings add is that the launch frequency is lost abruptly, at the coronal boundary.

One plausible cause is the saturation of the fluctuation amplitude proposed by Matteini et al.\cite{Matteini2018}. Alfv\'enic fluctuations in the solar wind keep the field strength $|B|$ nearly constant, so the tip of the field vector  moves on a sphere of radius $|B|$ and the mean change of the field over a time lag, $\delta B$, saturates at $\langle\delta B/|B|\rangle \sim 1$. At the scales where the amplitude reaches this level it cannot grow further with scale, which gives a $1/f$ spectrum. Here the starting point is a spectrum with its energy concentrated at the launch frequency, so that peak is the first part of the spectrum to reach an amplitude of order $|B|$ as the wind expands. Quantitatively (Methods), a spectrum steeper than $1/f$ can respect this limit over only a limited range of frequencies, so $1/f$ is the steepest spectrum that can extend over many decades.

\begin{figure}[t]
\centering
\safefig{\textwidth}{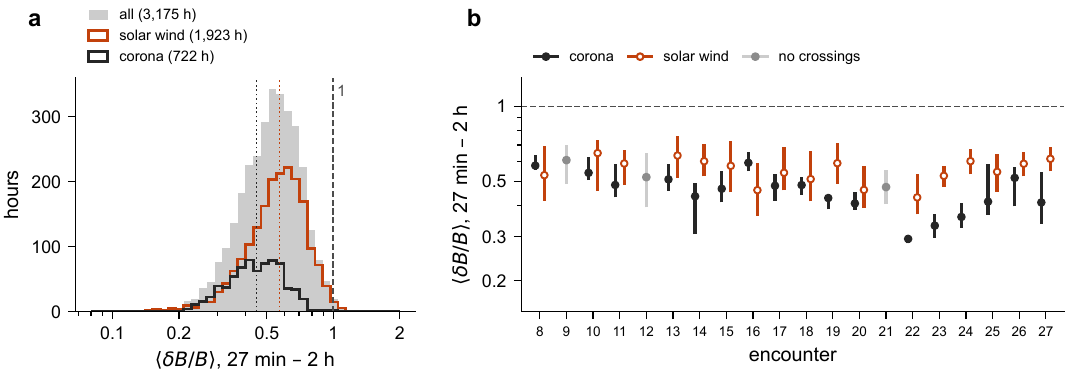}
\caption[Amplitude of the fluctuations at long lags]{\textbf{Amplitude of the fluctuations at long lags.} The measure is $\langle\delta B\rangle/\langle|B|\rangle$, the mean change of the magnetic field vector over a time lag divided by the mean field strength, averaged over the five longest lags of each highly Alfv\'enic four-hour window, 27\,min to 2\,h (Methods). \textbf{a}, Distribution over all windows of encounters \NDencFirst{} to \NDencLast{} (grey), in the corona (black) and in the solar wind of the encounters with crossings (orange); dotted lines mark the medians and the dashed line marks 1. \textbf{b}, Median and 25\% to 75\% range in each encounter, in the corona (filled) and in the solar wind (open); grey, encounters without crossings.}
\label{fig:sf}
\end{figure}

Because $\delta B/|B|$ grows as the wind expands, the $1/f$ range was predicted to form between the Alfv\'en surface and 0.3\,au and to disappear closer to the Sun. Encounter \NBenc{} shows the two regimes directly (Fig.~\ref{fig:boundary}c,f): in the corona the radial component stays close to $-|B|$, whereas away from perihelion the field swings through large angles while $|B|$ stays nearly constant. Figure~\ref{fig:sf} shows their measure, $\langle\delta B\rangle/\langle|B|\rangle$ averaged over lags from 27\,min to 2\,h, in every highly Alfv\'enic window (Methods). Its median is \NQcorMed{} in the corona and \NQwindMed{} in the solar wind, \NQwindNearMed{} within 30\,$\Rs$ and \NQwindFarMed{} beyond, and it stays below 1 in more than \NQpctBelowOne\% of the hours. The amplitude therefore grows outward towards the limit, but it does not change at the crossings themselves: the ratio of the solar-wind side to the corona side has a median of \NQratio.

An amplitude that grows gradually and a spectrum that changes abruptly need not conflict. We suggest that the formation of the $1/f$ range resembles a phase transition, in which a control parameter changes smoothly while the state of the system changes abruptly once a threshold is passed. Here the control parameter would be $\delta B/|B|$, and the state is where the fluctuation energy sits in frequency. Below the threshold the fluctuations are Alfv\'en waves on an otherwise unperturbed field, and they keep the frequency at which they were launched. Above it the constraint of constant $|B|$ caps the amplitude at the large scales, the $1/f$ range forms\cite{Matteini2018}, and the energy no longer sits only at the launch frequency.

In this picture the coronal boundary is where the threshold is reached. Its height would be set by the amplitude with which the waves are launched, and probably also by the super-radial expansion and other properties of the coronal hole that carries them, which would explain why it differs from stream to stream. Our measurements are consistent with this picture but do not establish it: on the corona side of the \NQnCross{} crossings the amplitude  ranges from \NQcrossCorLo{} to \NQcrossCorHi, so no single critical value is found. The threshold may depend on the frequency of the break and on the slope of the spectrum above it as well as on the amplitude (Methods). In the saturation picture the $1/f$ range should be born just below the launch frequency and grow towards lower frequencies with distance (Methods), as the three spectra of Fig.~\ref{fig:cuts}d and earlier observations indicate\cite{Davis2023,Huang2025_1f}. Whether Alfv\'en waves of growing amplitude pass abruptly from a wave state to a turbulent one is a question for theory and simulations.

\section*{Conclusion}

We have surveyed the highly Alfv\'enic wind measured by PSP in encounters \NDencFirst{} to \NDencLast, from the rising to the declining phase of solar cycle 25, and found its fluctuations in two distinct states. Close to the Sun the fluctuation energy sits near \NFfInMed\,mHz, the $1/f$ range is absent, and the measured frequency is, to within about \NIdopPct\%, the frequency of the waves in the frame of the Sun, which we take to be the frequency at which they were launched. Farther out the energy has spread to lower frequencies, the spectrum is close to $1/f$, and the launch frequency is lost. PSP passes from one state to the other abruptly, on the way in and on the way out, in \NFnMarked{} of the \NFnEnc{} encounters. The \NFnSteps{} crossings lie at a median of \NFrStepMed\,$\Rs$ from the Sun, near the Alfv\'en surface but not on it, and they are tied neither to a distance from the Sun, nor to a change of magnetic sector, nor to a change of source: the change is abrupt even within a single coronal hole.

We interpret this change as the crossing of a physical boundary, the coronal boundary. Inside it the plasma still carries the signal of its source; outside it that signal is lost and the plasma is solar wind. Unlike the Alfv\'en surface, which is a threshold on averaged quantities, the coronal boundary is a place where the fluctuations themselves are seen to change. The $1/f$ range of Alfv\'enic solar-wind turbulence forms beyond it, plausibly through the saturation of the fluctuation amplitude under the constraint of constant $|B|$\cite{Matteini2018}, and we suggest that the abruptness reflects a threshold that a gradually growing amplitude passes, in the manner of a phase transition. What sets the threshold, and hence the height of the boundary in a given stream, remains to be established. PSP now crosses the coronal boundary in every encounter at its lowest perihelion, so the corona inside it, and the waves in it at the frequency at which they left the Sun, can be measured directly.

\bibliographystyle{sn-nature}
\bibliography{refs}

\begin{figure}[t]
\centering
\safefig{\textwidth}{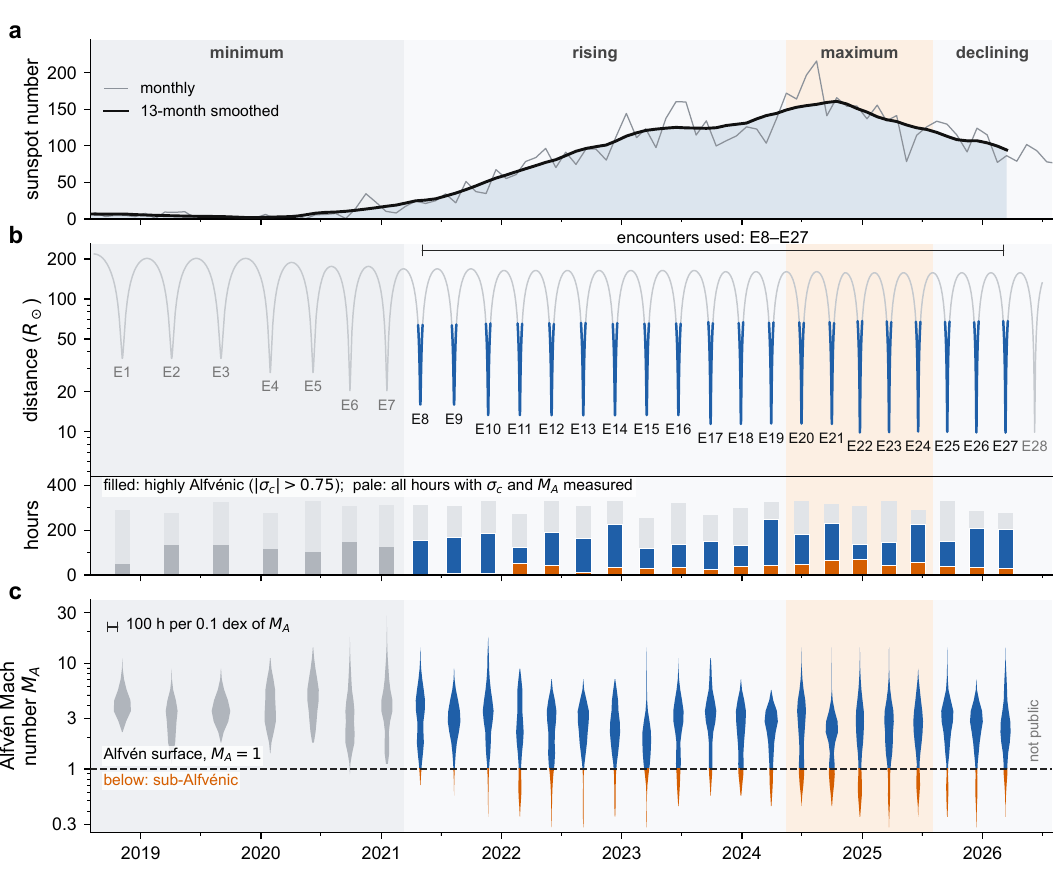}
\caption{\textbf{Solar cycle 25 and the Parker Solar Probe encounters used.} \textbf{a}, Monthly (thin grey line)
and 13-month smoothed (thick black line) sunspot number\cite{Clette2016}; shading marks the phases of the cycle.
\textbf{b}, Heliocentric distance of PSP (grey line); blue segments mark the 7 days before and after each perihelion of
the encounters used (E\NDencFirst--E\NDencLast). E28 is shown for context; its data are not yet public. Bars below: in those 14 days, the hours in which both the normalized cross helicity $\sigma_c$ and $M_A$ are measured (pale) and the hours of highly Alfv\'enic wind ($|\sigma_c| > 0.75$; filled; vermilion below and blue above the Alfv\'en surface; grey, E1--E7; Methods). \textbf{c}, Time
spent at each Alfv\'en Mach number $M_A$ in those 14 days, from four-hour averages: the width of each shape is the number
of hours per 0.1-dex bin of $M_A$, on one scale for all encounters (grey, E1--E7). The dashed line,
$M_A = 1$, is the Alfv\'en surface; for the encounters used, time above it is blue and time below it vermilion. The density is from QTN, interpolated across its gaps.}
\label{fig:data}
\end{figure}

\begin{figure}[p]
\centering
\safefig{\textwidth}{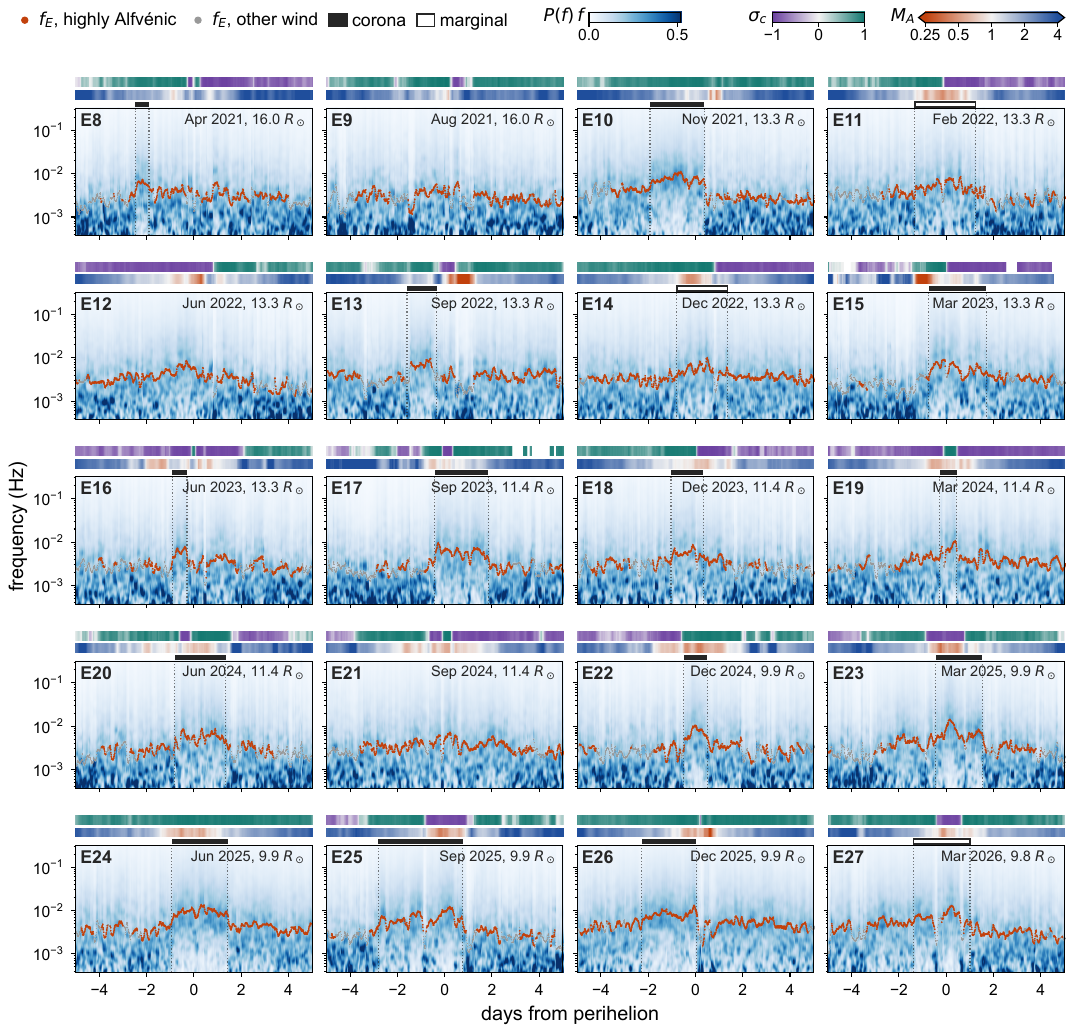}
\caption[The energy-carrying frequency in every encounter]{\textbf{The energy-carrying frequency in every
encounter used.} $P(f)f$ of the four-hour windows of encounters \NDencFirst{} to \NDencLast{} (month of perihelion and
perihelion distance in each panel), on a common axis of 5 days before and after perihelion, normalized as in Fig.~\ref{fig:boundary}g on the band from which $f_E$ is computed and
shown up to \NMshowTop\,Hz, on one colour scale.
Every window with a field spectrum is shown. In parts of E15 and E17, gaps in the plasma velocity leave $\sigma_c$ unmeasured; its strip is blank there. Dots, $f_E$ (orange, highly
Alfv\'enic; grey, other windows). The upper strip above each panel gives $\sigma_c$ of each window
(Methods), from purple ($-1$) through grey to teal ($+1$), signed by the field, not by the direction of propagation: for the outward waves of the highly Alfv\'enic wind, teal where the field points towards the Sun and purple where it points away. The lower strip gives $M_A$ of each window (as in Fig.~\ref{fig:data})
on a logarithmic colour scale centred on the Alfv\'en surface, $M_A = 1$: vermilion below it, blue above. The two crossings are found as in Fig.~\ref{fig:boundary} (Methods); where $f_E$ between them is at least
\NFratio{} times higher than on both sides, in \NFnMarked{} of the \NFnEnc{} encounters, faint dotted lines mark the crossings
and a dark bar the time between them, which we take to be inside the corona. The bar is filled for clear crossings, where the factor is at least \NFratioClear{} on both sides, and open for marginal ones (encounters \NFmarginal). The other encounters (\NFunmarked) are
left unmarked.}
\label{fig:spectrograms}
\end{figure}

\clearpage
\section*{Methods}

\paragraph{Normalized cross helicity.} We measure how Alfv\'enic the wind is by the normalized cross helicity of the fluctuations between $f_1 = 0.5$\,mHz and $f_2 = 0.1$\,Hz, periods of 10\,s to 33\,min, the longest periods a four-hour window can sample,
\begin{equation}
\sigma_c=\frac{\int_{f_1}^{f_2}\left[E^+(f)-E^-(f)\right]d\ln f}{\int_{f_1}^{f_2}\left[E^+(f)+E^-(f)\right]d\ln f},
\label{eq:sigmac}
\end{equation}
where $E^\pm(f)$ are the energies per logarithmic frequency of the Els\"asser fields $\mathbf z^\pm=\mathbf v\pm\mathbf b/\sqrt{\mu_0 m_p n}$ in a window, $\mathbf z^+$ propagating against the magnetic field and $\mathbf z^-$ along it. Equivalently, $\sigma_c$ is the average over the band of $\sigma_c(f)=[E^+(f)-E^-(f)]/[E^+(f)+E^-(f)]$, weighted by the fluctuation energy $E^+(f)+E^-(f)$ at each scale. We do not refer the sign to the direction of propagation, so that it keeps the direction of the field: waves propagating away from the Sun give $\sigma_c>0$ where the field points towards the Sun ($\langle B_R\rangle<0$) and $\sigma_c<0$ where it points away. Waves propagating against the field carry a share $(1+\sigma_c)/2$ of the fluctuation energy in this band, and a window is highly Alfv\'enic when $|\sigma_c| > 0.75$, that is, when waves propagating one way carry at least 87.5\% of it.

The magnetic field from FIELDS, the proton velocity from SPAN-i and the QTN electron
density (from the V1--V2 antennas, else from the V3--V4 antennas, else from the low-frequency receiver with its best quality flag, which reads 6\% lower than V1--V2 where both exist) are averaged onto a common 3.5-s grid, gaps of up to four grid steps are bridged linearly, and the fields
$\mathbf v\pm\mathbf b/\sqrt{\mu_0 m_p n}$ are formed. Where this gives no $\sigma_c$ for a window, we compute it again with two fallbacks: the proton velocity from the SPC Faraday cup\cite{Kasper2016}, with its quality flag clear, where SPAN-i has none, and the SPAN-i density, passed through a 10-minute running median and not rescaled, where QTN is missing for more than 300\,s. They give $\sigma_c$ for \NDhFill\,h of the \NDhSigAll\,h of windows with one in encounters \NDencFirst--\NDencLast, \NDhFillAlf\,h of them highly Alfv\'enic. Windows that QTN measures keep their QTN value: in E10 and E12, where QTN exists, the SPAN-i density in its place changes $|\sigma_c|$ by a median of \NSSpanUnscDropA{} and \NSSpanUnscDropB{} in the highly Alfv\'enic windows, and \NSSpanUnscA{} and \NSSpanUnscB{} of them stay highly Alfv\'enic. Each RTN component of these fields over the whole encounter is
transformed with a Morlet wavelet ($\omega_0 = 6$, eight scales per octave)\cite{TorrenceCompo1998}, and coefficients closer
than one e-folding time, $\sqrt2\,s$ at scale $s$, to a data gap or to the ends of the series are discarded. The energy per
logarithmic frequency is the wavelet power summed over the three components and divided by the scale,
$E(f,t)=\sum_i|W_i(s,t)|^2/s$ with $s\simeq1/f$. Its mean over the valid samples of a window gives $E^\pm(f)$. A scale is used if at least half of its
samples in the window are valid, and $\sigma_c$ (equation~\ref{eq:sigmac}) is computed if at least 80\% of the scales from
\NSPerMin\,s to \NSPerMax\,s (\NSfBot--\NSfTop\,mHz; the shortest period is three grid steps) are used.

Equation~(\ref{eq:sigmac}) is the usual normalized cross helicity, restricted to a band. Because $\int E^\pm\,d\ln f$
is, up to a constant, the variance of $\mathbf z^\pm$ in the band\cite{TorrenceCompo1998},
$\sigma_c=(\langle|\delta\mathbf z^+|^2\rangle-\langle|\delta\mathbf z^-|^2\rangle)/(\langle|\delta\mathbf z^+|^2\rangle+\langle|\delta\mathbf z^-|^2\rangle)$
for the fluctuations band-passed to \NSfBot--\NSfTop\,mHz. It differs from the usual estimate in three ways. The band leaves
out the stream structure on scales longer than about half an hour, and the shortest scales, where the noise of the SPAN-i
velocity is largest. The wavelet removes the background, so no running mean has to be chosen. And it is a ratio of
energies, not a mean of ratios, so it gives the share of the band's energy carried by the waves propagating one way, $(1\pm\sigma_c)/2$.

The frequency-resolved $\sigma_c(f)=[E^+(f)-E^-(f)]/[E^+(f)+E^-(f)]$ of the highly Alfv\'enic windows, multiplied by $-\mathrm{sign}\langle B_R\rangle$ of each window so that outward waves count as positive in either polarity, has a median
of \NSScMidLo--\NSScMidHi\ between 0.5 and 17\,mHz and falls to \NSScThirty\ at 33\,mHz and \NSScTen\ at \NSfTop\,mHz, where the SPAN-i velocity noise, which adds to both fields alike, becomes
comparable to the waves. Weighting by energy keeps this end from dominating: periods below 30\,s hold a median
\NSShare\ of the band's energy. The windows of Fig.~\ref{fig:data}b hold \NShAlfQ\,h of highly
Alfv\'enic wind. The usual estimate, from the
fluctuations of $\mathbf v$ and $\mathbf b$ about their four-hour means in a window, also counts the stream structure on
scales from 33 minutes to four hours, which the band leaves out. It selects \NSVanH\,h, \NSVanBoth\,h of them in
common, and the median difference between the two is \NSVanMedDiff.

A highly Alfv\'enic window must also have QTN over more than half of it (with the fallbacks above, a density from QTN or SPAN-i).

\paragraph{Wavelet power spectrum.} We use the FIELDS magnetic field in RTN coordinates, four samples per
0.874-s cycle\cite{Bale2016}, averaged into bins of $\Delta t = \NMdt$\,s. A four-hour window holds \NMnWin{} bins. It is
used if at least \NMcover\% of them hold data, no gap is longer than \NMmaxGap\,s;
its gaps are bridged by linear interpolation, and a gap at either end takes the nearest value. Each component $B_i$ ($i = R, T, N$) of the window is transformed with a
Morlet wavelet ($\omega_0 = 6$)\cite{TorrenceCompo1998}. This gives coefficients $W_i(s,t)$ at scales $s$ spaced by
a factor $2^{1/\NMperOct}$, from the Fourier period $\lambda s = 2\Delta t = 1$\,s upwards, where $\lambda = 1.033$ is
the ratio of Fourier period to scale; the frequency of a scale is $f = 1/(\lambda s)$.

The wavelet power $|W_i(s,t)|^2$ is a map in scale and time. Near either end of the window the coefficients
include the edge of the data. The region where this matters is the cone of influence\cite{TorrenceCompo1998}: at
scale $s$, the times within about the e-folding time $\sqrt2\,s$ of either end ($\sqrt2\,s/\lambda$ in our
implementation). To turn the map into a one-dimensional spectrum we average the power at each scale over the $N_s$
times $t \in T_s$ that lie outside the cone of influence, sum the three components and normalize:
\begin{equation}
P(f) = 2\Delta t \sum_{i=R,T,N} \frac{1}{N_s}\sum_{t\in T_s} |W_i(s,t)|^2, \qquad f = \frac{1}{\lambda s}.
\label{eq:psd}
\end{equation}
With the normalization of ref.~\citenum{TorrenceCompo1998}, $P(f)$ is the one-sided trace power spectral density, in
nT$^2$\,Hz$^{-1}$: white noise of variance $\sigma^2$ per component gives $P = 6\sigma^2\Delta t$ at every scale. It is
the time-averaged (global) wavelet spectrum, a smoothed estimate of the Fourier spectrum\cite{TorrenceCompo1998},
taken only over the times that the edges do not affect. The cone of influence widens with scale, so the longest scales
have few such times. We keep the scales at which at least half of the window lies outside the cone; for a four-hour
window these are periods from \NMperMin\,s to \NMperMax\,min, frequencies from \NMfMin\,mHz to \NMfMax\,Hz. This is
the spectrum of Huang et al.\cite{Huang2024_2min}.

\paragraph{Energy-carrying frequency.} Because $P(f)\,df = P(f)f\,d\ln f$, the product $P(f)f$ is the energy
per unit logarithmic frequency. We define the frequency that carries the fluctuation energy by
\begin{equation}
\ln f_E = \frac{\int \ln f\; P(f) f\, d\ln f}{\int P(f) f\, d\ln f},
\label{eq:fE}
\end{equation}
with both integrals over the kept frequencies, \NMfMin\,mHz to \NMfMax\,Hz. On a logarithmic axis, $f_E$ is the centre
of the energy of the fluctuations in the window. It needs no fit, and its band is set by the window: every scale that a
four-hour window resolves. In Fig.~\ref{fig:boundary}g, Fig.~\ref{fig:cuts}a,c and Fig.~\ref{fig:spectrograms}, $P(f)f$ of each window is divided by $\int P(f)f\,d\ln f$, so that every column has unit
area, over the band on which equation~(\ref{eq:fE}) gives $f_E$, and shown from \NMfMin\,mHz to \NMshowTop\,Hz; the
frequencies above \NMshowTop\,Hz, left out of the plots, hold a median \NMhidden\% of the energy (95th percentile
\NMhiddenHi\%).

\paragraph{Crossings.} We locate the crossings of the coronal boundary, the two abrupt changes of $f_E$, along an encounter from its highly Alfv\'enic windows.
The two times that split $\ln f_E$ into three segments of constant mean with the least summed squared deviation, each
segment at least ten windows long, are the crossings, each placed midway between the windows on either
side; Figs.~\ref{fig:boundary} and \ref{fig:spectrograms} mark them. Around each, a step function $\ln f_E = m + h\tanh[(t-t_0)/w]$ is
fitted by least squares to the windows within 0.6 days. It gives its size $e^{2|h|}$ and
its width from 10\% to 90\% of the change, $2w\,\mathrm{artanh}\,0.8 \approx 2.2\,w$. In Fig.~\ref{fig:spectrograms}
the split uses the highly Alfv\'enic windows within 5 days of perihelion, and the crossings are marked only where the
geometric mean of $f_E$ in the middle segment is at least \NFratio{} times that of each outer segment. We
lowered this threshold from \NFratioStrict{} to \NFratio{} after seeing that encounters \NFborder{} reach \NFborderLo{} to
\NFborderHi{} on their weaker side; with \NFratioStrict, \NFnMarkedStrict{} encounters and \NFnStepsStrict{} crossings are
marked. Of the encounters without marked crossings, encounter \NFgradual{} comes closest: $f_E$ between the two times is \NFgradualIn{} and \NFgradualOut{} times higher than on the two sides, but it changes gradually rather than abruptly. We call the crossings of an encounter clear where the factor is at least \NFratioClear{} on both sides and marginal otherwise; as no encounter has its weaker side between \NFgapLo{} and \NFgapHi, any threshold in that range gives the same \NFnClear{} clear encounters. Wind speeds on either side of a
crossing are medians over 12 hours, leaving out the 2 hours around it; $M_A$ and the heliocentric distance at a crossing are interpolated between windows. We call the time between the two crossings of an encounter the corona and the time outside them the solar wind. The polarity of the field on either side of a crossing is the sign of the mean radial field over the \NFfpHours\,h before and the \NFfpHours\,h after it.

\paragraph{Spectrum at low frequencies.} For the corona and for the solar wind of an encounter we average the normalized $P(f)f$ of the highly Alfv\'enic windows. The slope at low frequencies is that of a least-squares line through $\ln P$ against $\ln f$ of this average between 0.5 and 2\,mHz. The share of the energy at low frequencies is the integral of the averaged $P(f)f$ over $\ln f$ below 1\,mHz, divided by its integral over the whole band of equation~(\ref{eq:fE}). In encounter \NBenc{} the solar wind before the first crossing and after the second are treated separately; in the statistics over all encounters with crossings the two sides are taken together.

\paragraph{Footpoints.} We trace each four-hour window back to the photosphere in two parts. From PSP's
Carrington position (JPL Horizons) we follow a Parker spiral, at the harmonic mean of the measured radial speed in the
window, to a source surface at 2.5\,$\Rs$. From there we follow the field of a potential-field source-surface
model\cite{AltschulerNewkirk1969,Schatten1969} (sunkit-magex, 35 radial grid points) computed from the GONG
zero-point-corrected synoptic magnetogram nearest perihelion, resampled to 1$^\circ$, down to the photosphere.
Open-field regions are the cells of a 1$^\circ$ photospheric grid whose field lines reach the source surface. To compare the footpoints on the two sides of
a crossing we take the great-circle distance between their mean positions over the \NFfpHours\,h before and the
\NFfpHours\,h after it; a footpoint lies in the open region of its polarity nearest to it. Open regions are the connected sets of open cells of one polarity; an encounter is counted as sampling a region if the footpoints of at least \NSminH\,h of its highly Alfv\'enic windows between the crossings lie in it.

\paragraph{Amplitude at long lags.} Following Matteini et al.\cite{Matteini2018}, for a time lag $\tau$ we take $\delta B(\tau) = \langle|\mathbf{B}(t+\tau)-\mathbf{B}(t)|\rangle$, averaged over the window, and divide it by the mean field strength $\langle|B|\rangle$ of the window. We compute it at 25 lags spaced logarithmically from 1\,s to 2\,h and average the five longest (27\,min, 40\,min, 57\,min, 83\,min and 2\,h). The value at a crossing is the median over the highly Alfv\'enic windows within 12\,h on each side.

\paragraph{Geometric limit of the increments.} When $|\mathbf B|$ is constant, $\mathbf B = |B|\,\hat{\mathbf b}$ and $|\mathbf B(t+\tau)-\mathbf B(t)| = 2|B|\sin(\psi/2)$, where $\psi$ is the angle between the two directions. The increment never exceeds $2|B|$, the value for antiparallel fields, but its mean is bounded more tightly. At lags long compared with the correlation time the two directions are independent draws from the distribution of $\hat{\mathbf b}$ in the window, and $\langle\delta B\rangle/|B|$ tends to the mean chord between two such draws, $L$. For directions spread uniformly over the sphere $L = 4/3$; over a hemisphere centred on the mean field, the geometry of one-sided fluctuations\cite{Gosling2009,Matteini2014}, $L \approx 1.13$. For directions distributed as $\exp(\kappa\cos\theta)$ about the mean field, a convenient one-parameter family, $L = 0.32$, 0.55, 0.76, 0.95 and 1.25 for a mean cosine $\langle\cos\theta\rangle = 0.97$, 0.90, 0.80, 0.67 and 0.31 (Monte Carlo, $4\times10^5$ pairs). The same constraint bounds the r.m.s.\ amplitude: $\langle|\delta\mathbf B|^2\rangle = |B|^2 - |\langle\mathbf B\rangle|^2 \le |B|^2$, so that $\delta B_{\rm rms}/|B|$ can approach one only as the mean field vanishes.

\paragraph{Spectrum and increments.} The second-order structure function of the field is related to the one-sided trace spectrum by $S_2(\tau) = \langle|\mathbf B(t+\tau)-\mathbf B(t)|^2\rangle = 2\int_0^\infty P(f)\,[1-\cos(2\pi f\tau)]\,df$. For $P \propto f^{-\alpha}$ with $1 < \alpha < 3$ over the frequencies $f \sim 1/\tau$, $S_2 \propto \tau^{\alpha-1}$; for $\alpha = 1$, $S_2$ grows as $\ln\tau$; and for $\alpha < 1$ it saturates. Taking $\langle\delta B\rangle \propto S_2^{1/2}$, the increment at the lowest frequency $f_{\min}$ of a spectrum $f^{-\alpha}$ continued from a break at $f_b$ is $\delta B(\tau_b)\,(f_b/f_{\min})^{(\alpha-1)/2}$, which, divided by $L|B|$, gives the parameter $\Lambda$ defined below (equation~\ref{eq:Lambda}).

\paragraph{Saturation and the steepest spectrum.} If $P \propto f^{-\alpha}$ over a range of frequencies, the increment of the field over the corresponding lags grows as $\delta B(\tau) \propto \tau^{(\alpha-1)/2}$ for $\alpha > 1$, and only as $(\ln\tau)^{1/2}$ for $\alpha = 1$. A field of constant magnitude, on the other hand, cannot change by more than a fixed fraction of $|B|$ however long the lag: for directions spread uniformly over the sphere $\langle\delta B\rangle/|B| = 4/3$, over a hemisphere about 1.13, and less when the directions cluster about the mean field. A spectrum steeper than $1/f$ can therefore extend over only a limited range of frequencies before it violates this bound, and $1/f$ is the steepest spectrum that can extend over many decades. In the corona the spectrum is nearly flat below the break and close to $f^{-3/2}$ above it, with the energy at the break\cite{Huang2024_2min}: such a spectrum respects the bound at every amplitude, because the increments saturate at lags longer than the wave period. Wave action conservation in the expanding wind, however, makes $\delta B/|B|$ grow at every frequency, and with it the amplitude at the break. The question is then what happens to the spectrum below the break once the steep spectrum that the waves would otherwise develop there would carry the increments beyond the geometric bound.

The amplitude at long lags does not change at the crossings (Fig.~\ref{fig:sf}). This is what the saturation picture predicts. At lags longer than the wave period the increments of a spectrum that is flat below the break have already saturated, at the r.m.s.\ amplitude of the waves, while those of a $1/f$ spectrum grow only logarithmically, so that a measure taken at long lags changes little across the crossing. The values themselves show that the bound is close. The coronal median of \NQcorMed{} corresponds, for a constant $|B|$, to field directions with a mean cosine of about 0.93 to the mean field, well within the geometric limit. But an $f^{-3/2}$ spectrum continued from the break at 8\,mHz down to the lowest frequency resolved here, 0.37\,mHz, would raise the increments by a factor $(8/0.37)^{1/4} \approx 2.2$, to about 1.0, and an $f^{-5/3}$ spectrum by $(8/0.37)^{1/3} \approx 2.8$, to about 1.25: in either case to the geometric limit itself. Near the coronal boundary the steep spectrum is therefore forbidden over precisely the decade of frequencies in which the $1/f$ range appears.

If the formation of the $1/f$ range is a threshold phenomenon, the control parameter is not the amplitude at long lags itself but the amplitude that the steep spectrum would reach, measured against the geometric bound,
\begin{equation}
\Lambda = \frac{\delta B(\tau_b)}{L\,|B|}\left(\frac{f_b}{f_{\min}}\right)^{(\alpha-1)/2},
\label{eq:Lambda}
\end{equation}
where $f_b = 1/\tau_b$ is the frequency of the break, $\alpha$ the slope above it, $f_{\min}$ the lowest frequency considered and $L$ the geometric limit of $\langle\delta B\rangle/|B|$ for the distribution of field directions in the window (above). The state is the shape of the spectrum below the break. The threshold would be $\Lambda \simeq 1$. Because $\Lambda$ depends on the frequency of the break and on the slope above it as well as on the amplitude, the amplitude on the corona side of the crossings need not take a single value. We have not evaluated $\Lambda$ along the encounters.

The constraint of constant $|B|$ does not by itself create the $1/f$ range: a spectrum that is flat below the break satisfies the bound at any amplitude. What the constraint does is to limit how steep the spectrum below the break can become as the nonlinear evolution of the waves extends the steep range to lower frequencies. The $1/f$ range should therefore be born just below the break, at the launch frequency, and grow towards lower frequencies with distance, its lower edge $f_1$ moving down into the flat part of the spectrum. This is consistent with the gradual steepening at low frequencies within the single stream of encounter 10\cite{Davis2023} and with the displacement of the $1/f$ range to lower frequencies as the wind expands\cite{Huang2025_1f}. Farther out a second, slower front must follow, the inertial range advancing into the $1/f$ range from above and carrying the upper break from the launch frequency down to the frequencies of about $10^{-3}$\,Hz found in the fast wind at 1\,au. The $1/f$ range of Alfv\'enic wind would then be the marginal state of spherically polarized Alfv\'en waves whose amplitude has grown to the bound.

\paragraph{Frame of the measurements.} Following Huang et al.\cite{Huang2024_2min}, we use three frames: that of
the Sun, in which the corona and the wind are steady; that of the plasma, moving outward at $U$; and that of PSP. A
wave launched at frequency $f_0$ has frequency $f_0 V_A/(U + V_A)$ in the frame of the plasma and
$f_{\rm PSP} = f_0\,(U + V_A - V_{r,\rm PSP})/(U + V_A)$ in that of PSP. For each of the \NInDop{} highly Alfv\'enic
windows within a factor of two of $M_A = 1$ in the encounters of Fig.~\ref{fig:spectrograms}, we take
$U = (R - \Rs)/t_{\rm adv}$, where $t_{\rm adv}$ is the mean advection time from the Sun over the window, so that $U$ is
the harmonic mean of $V_r$ and no larger than its mean; $V_A = U/M_A$; and $V_{r,\rm PSP}$ from the change of PSP's
heliocentric distance between windows. Both estimates are at most their true values, so the departure of
$f_{\rm PSP}/f_0$ from one is, if anything, overestimated. PSP's speed across the radial field in the frame of the Sun
is $V_\perp = h/R - \Omega R$, where $h$ is the specific angular momentum of the orbit, from the perihelion distance and
the vis-viva speed there, with the semi-major axis set by the time between perihelia (perihelion speeds of
\NVvPeriLo{} to \NVvPeri\,km\,s$^{-1}$), and $\Omega$ is the sidereal Carrington rotation rate; latitude and the small
inclination of the orbit to the solar equator are neglected. In the \NVnCor{} highly Alfv\'enic windows of the corona,
periodic structures fixed in the frame of the Sun are swept past PSP at $f_E$ if they are
$V_\perp/f_E$ apart across the field (median \NVlamMed\,Mm); carried by radially expanding field, they keep their
angular spacing, so the frequency at which they pass scales as $V_\perp/R$. Over all these windows the slope of $\ln f_E$ against $\ln(V_\perp/R)$ is \NVslope, against 1 for sweeping. Within single encounters it is \NVslopeIn.

\paragraph{Use of large language models.} Claude (Anthropic) was used extensively in this work, under the direction of Z.H.: to write and run the analysis code, to make the figures, and to draft and edit the text. The authors have checked the analysis and the text and take full responsibility for them.

\paragraph{Data availability.} All data used here are public. The PSP data are available from NASA's Space Physics Data Facility (\url{https://spdf.gsfc.nasa.gov/pub/data/psp/}): the FIELDS level-2 magnetic field in RTN coordinates at four samples per cycle, the FIELDS level-3 QTN electron density, the SWEAP SPAN-i level-3 proton moments and the SWEAP SPC level-3 moments. The GONG synoptic magnetograms are available from the National Solar Observatory (\url{https://gong.nso.edu}), the sunspot number from SILSO, Royal Observatory of Belgium (\url{https://www.sidc.be/SILSO}), and the ephemeris of PSP from JPL Horizons (\url{https://ssd.jpl.nasa.gov/horizons}).

\paragraph{Code availability.} The analysis uses the open-source Python packages NumPy, SciPy, pandas, Matplotlib, cdflib, pycwt, Astropy, SunPy and sunkit-magex. The code that produces every number and figure of this paper will be made public on publication.

\section*{Acknowledgements}
Parker Solar Probe was designed, built, and is now operated by the Johns Hopkins Applied Physics Laboratory as part of NASA's Living with a Star (LWS) program (contract NNN06AA01C). We thank the FIELDS and SWEAP teams for making the data public. This work uses GONG data from the National Solar Observatory Integrated Synoptic Program, which is operated by the Association of Universities for Research in Astronomy under a cooperative agreement with the National Science Foundation. This research was funded in part by the FIELDS experiment on the Parker Solar Probe spacecraft, designed and developed under NASA contract UCB \#00010350/NASA NNN06AA01C, by the NASA Parker Solar Probe Observatory Scientist grant NNX15AF34G, by NASA HTMS 80NSSC20K1275 and by NASA AIAH 80NSSC26K0128. R.J.M. is supported by a UKRI Future Leader Fellowship (RiPSAW-MR/T019891/1).

\section*{Author contributions}
Z.H. conceived and designed the study, carried out the analysis and wrote the manuscript. M.V. contributed to the conceptual framework and to the saturation argument for the $1/f$ range, and provided guidance throughout. R.J.M. and T.A.S. contributed the comparison with remote-sensing observations of Alfv\'enic waves in the low corona. L.M. contributed to the interpretation of the $1/f$ range and of the measured frequencies. J.W. carried out an early extension of the analysis to later encounters. Y.D., K.J. and A.T. contributed to the discussion and interpretation of the results. All authors reviewed the manuscript.

\section*{Competing interests}
The authors declare no competing interests.

\section*{Additional information}
Correspondence and requests for materials should be addressed to Zesen Huang.

\end{document}